\documentclass[twocolumn,secnumarabic,amssymb, nobibnotes, aps, prd,superscriptaddress]{revtex4-2}

\usepackage{graphicx}
\usepackage{dcolumn}
\usepackage{bm}
\usepackage{tabularx}
\usepackage{upgreek}
\usepackage{multirow}
\usepackage{rotating} 
\usepackage{caption}  
\usepackage{subcaption}
\usepackage{amsmath}
\usepackage{siunitx}
\usepackage{xfp}
\usepackage{chngcntr}

\begin{document}

\title{Mountains and Seas: Ceramic Fused Filament Fabrication (CF$^3$) of Lunar Regolith Mare and Highlands Simulant}

\author{Ralf Eickhoff}\email{ralf.eickhoff@kit.edu}\affiliation{Karlsruhe Institute of Technology, Institute for Applied Materials,  76344 Eggenstein-Leopoldshafen, Germany}

\author{Louisa Besenbeck}\affiliation{Institute for Frontier Materials on Earth and in Space, Deutsches Zentrum für Luft- und Raumfahrt (DLR), 51170 Cologne, Germany}

\author{Robin Turgut}\affiliation{Institute for Frontier Materials on Earth and in Space, Deutsches Zentrum für Luft- und Raumfahrt (DLR), 51170 Cologne, Germany}

\author{Matthias Sperl}\affiliation{Institute for Frontier Materials on Earth and in Space, Deutsches Zentrum für Luft- und Raumfahrt (DLR), 51170 Cologne, Germany}\affiliation{Department for Theoretical Physics, University of Cologne, Zülpicher Strasse 77, 50937 Cologne, Germany}

\author{Jan Philipp Gabriel}\affiliation{Institute for Frontier Materials on Earth and in Space, Deutsches Zentrum für Luft- und Raumfahrt (DLR), 51170 Cologne, Germany}

\author{Marlo Kunzner}\email{marlo.kunzner@dlr.de}\affiliation{Institute for Frontier Materials on Earth and in Space, Deutsches Zentrum für Luft- und Raumfahrt (DLR), 51170 Cologne, Germany}\affiliation{Department for Theoretical Physics, University of Cologne, Zülpicher Strasse 77, 50937 Cologne, Germany}

\begin{abstract}
As humanity's goal of populating the Moon moves closer and closer, indicated by the Artemis missions, it is imperative to create tools and habitats for humans on the Moon. The Moon's surface, however, is made of hard, sharp granular material called lunar regolith. On many lunar sites, the regolith is basaltic, with a composition that closely resembles volcanic rocks or ashes found on Earth. This work focuses on establishing the possibility of manufacturing 3D-printed samples via ceramic fused filament fabrication ($CF^3$) with filaments made of lunar regolith simulant for in-situ resource utilization (ISRU) applications. The samples made by $CF^3$ underwent preliminary mechanical testing and show relative densities of up to 92~\%, Young's moduli of up to 84~GPa and flexural strengths of up to 110~MPa, about twenty times as strong as concrete. This is especially high compared to other sintering techniques like laser, microwave or solar sintering. We believe that $CF^3$ samples can benefit humanity in building highly precise tools out of lunar regolith, while keeping energy consumption and payload weight from the earth low.
\end{abstract}

\maketitle
\section{Introduction}
\label{Sec:Intro}

The long-term vision of building a permanent habitat and science station on the lunar surface will benefit all of humanity. However, the significant cost associated with transporting raw materials from Earth to the Moon is still a drawback. Therefore, to reduce the costs, this has prompted the exploration of in-situ resource utilization (ISRU) \cite{matsumoto1998construction}. The most common material on the lunar surface is lunar regolith, which consists primarily of silica, alumina, calcium oxide, iron oxide, magnesium oxide, and titanium oxide \cite{badescu2023handbook}. It has demonstrated its potential in withstanding thermal cycles and radiation in its respective environment \cite{miller2009lunar,akisheva2021utilisation}. However, given the significant variations in lunar regolith properties \cite{colwell2007lunar,McKay1990PropertiesLunarRegolith}, including powder composition, morphology, and particle size distribution, the utilization of regolith for construction and other applications remains a substantial challenge for ISRU.

Despite this challenge, numerous techniques have been developed to utilize this material in realistic construction applications. One such approach involves using a brick-making process that incorporates a polymer material to bind the regolith powder together \cite{Torre2025RegolithRichPEEK,Torre2024LowBinder}. In the context of components that demand greater geometric flexibility and resolution, new manufacturing techniques are necessary. One potential solution is additive manufacturing (AM). To date, various approaches have been documented in the existing literature \cite{Suhaizan2023RegolithSintering,Korniejenko2022Overview}. In particular, both 3D laser and 3D solar sintering enable the fabrication of relatively complex components without requiring auxiliary materials beyond the regolith powder \cite{Balla2012DirectLaserFabrication,Meurisse2018Solar3DPrinting}. However, these methods are constrained by substantial machinery and maintenance costs, as well as high energy demands or a strict dependency on solar positioning \cite{Suhaizan2023RegolithSintering}. Other printing methods include Direct Ink Writing (DIW) \cite{Ma2026BioinspiredBarriers} or Digital Light Processing (DLP) \cite{Liu2019DigitalLightProcessing}, which allow the manufacturing of small components. 

Fused Filament Fabrication (FFF) represents another promising manufacturing approach. In this process, regolith powder is incorporated into a polymeric binder system to produce a highly filled composite suitable for filament extrusion and subsequent printing. This printing method offers several advantages, including cost-effectiveness, ease of maintenance, and the ability to process a wide range of materials. Furthermore, the polymeric binder allows for safe handling of fine regolith powder. Frequently employed binder polymers include polyethylene (PE) \cite{Zaccardi2022RadiationShielding,Moazen2025LDPELunarRegolith}, polyether ether ketone (PEEK) \cite{Azami2025PEEKRegolith,Malekpour2025PEKKMars,Malekpour2026LunarPEKK}, polylactide (PLA) \cite{AlexanderRoy2025BasaltPLA,Gelino2024RegolithPolymerComposites}, and polyamide (PA) \cite{Pichard2025BasaltPA12}. However, the retention of the polymeric binder within the final component may compromise its resistance to the harsh environmental conditions of the lunar surface. To enhance the mechanical properties, it is therefore advantageous to remove the binder phase after shaping and subsequently perform a sintering process. This manufacturing method is also known as Ceramic Fused Filament Fabrication ($CF^3$).
$CF^3$ follows a strict process chain which is subdivided into five steps: (1) characterization, selection, and compounding of the regolith powder and the polymers to the so-called feedstock; (2) extrusion of filaments; (3) printing of components using $CF^3$; (4) debinding; and (5) sintering. 

In extrusion-based manufacturing, binder polymers must satisfy several requirements, some of which are partly conflicting. They must provide sufficient flexibility for filament handling, enable the shaping of components with a high resolution, and maintain the structural integrity of the printed green body. Furthermore, they must be completely removable during debinding without generating defects or leaving residual organic contamination. Consequently, multi-component binder systems comprising different polymers and additives are used, with their composition tailored to the selected debinding method. The combined solvent and thermal debinding process is one of the most established debinding strategies, due to its cost efficiency and its ability to minimize generation of defects. During solvent debinding, the soluble polymer is dissolved, generating an open-pore network. This pore network subsequently allows the removal of the remaining backbone polymer and additives during thermal debinding, thereby reducing the risk of cracks and blisters. Solvent debinding is usually carried out using organic solvents \cite{Clemens2023CeramicMEAM,Bhandari2024UltrafastSintering}. However, there is ongoing work to replace potentially hazardous organic solvents with water in order to reduce costs and risks \cite{Heim2025WaterDebinding,Noetzel2020AluminaFFF, Eickhoff2025CF3Zirconia}. The water required for solvent debinding could be extracted from lunar ice \cite{Kiewiet2025ReviewWaterExtraction,Kiewiet2026LUWEX}. Through a closed-loop process in which the water is distilled to separate it from the soluble polymer, water consumption is potentially low. The final step to obtain dense regolith components is sintering. During sintering, diffusion-driven mass transport leads to particle bonding, pore reduction, and densification. The resulting microstructure and material properties can be controlled by adjusting the sintering temperature and time.

Various research groups have investigated the sintering of lunar regolith simulants. However, achieving high densification remains challenging due to the complex composition of regolith, which contains numerous constituents with markedly different melting and sintering characteristics \cite{indyk2017structural,warren2022effect}. In addition, sintering behavior is strongly influenced by particle-related parameters such as particle size, particle size distribution, and specific surface area (SSA). Therefore, the use of finer regolith dust instead of unsieved  regolith is a promising approach. The increased specific surface area of finer particles could enhance sintering activity and thereby improve the achievable relative density of components manufactured by $CF^3$. 

In this work, we developed a binder system that enables the safe and cost-effective manufacturing of dense lunar regolith components via $CF^3$. Mechanical testing (bending, hardness) and non-destructive analysis (ultrasound, computed tomography) were then carried out on the sintered parts.

\section{Materials and Methods}

\subsection{Material Section}

\subsubsection{Regolith Simulant}

During the Apollo missions, approximately 400 kilograms of lunar regolith were retrieved and brought back to Earth \cite{mclemore2009need}. Therefore, the quantity of lunar regolith is inadequate for substantial research. This has led to a growing demand for simulants. For this work, the two lunar regolith simulants LHS-1D (Lunar Highlands Simulant) and LMS-1D (Lunar Mare Simulant) from SRT (Space Resource Technologies, Oviedo, USA) were utilized (Table I). To enhance sintering, both simulants were employed in their dust variant (particle diameter $<$30 µm).

\begin{table}[h]
\label{tab:RegoComp}
\centering
\caption{Regolith composition (wt.\%) according to the vendor \cite{spaceresourcetech2024lhs1d}}
\begin{tabular}{lcc}
\hline
 & LHS-1D & LMS-1D \\
\hline
SiO$_2$   & 49.1 & 47.4 \\
Al$_2$O$_3$ & 26.3 & 14.0 \\
CaO       & 13.5 & 8.3 \\
Na$_2$O   & 2.6  & 1.7 \\
Fe$_2$O$_3$ & --  & 8.7 \\
K$_2$O    & 0.3  & 0.4 \\
MgO       & 2.9  & 14.9 \\
MnO       & 0.1  & 0.2 \\
P$_2$O$_5$ & 0.2  & 0.2 \\
TiO$_2$   & 0.6  & 2.7 \\
FeO       & 3.2  & -- \\
\hline
\end{tabular}
\end{table}

Understanding the properties of the powder is essential to adjust the thermoplastic binder system to suit the specific powder type, thereby ensuring the optimal rheological properties of the feedstock. Therefore, the density was measured by helium pycnometry (AccuPyc II 1340, Micromeritics Instr. Corp., Norcross, GA, USA), the particle size distribution was analyzed by laser diffraction (LA-950 Horiba Ltd., Kyoto, Japan), and SSA was determined via the BET method (Gemini VII 2390, Micromeritics Instr. Corp., Norcross, GA, USA). Table \ref{tab:Sizes} offers a comprehensive overview of the measured particle properties. SEM images of the powder can be found on the manufacturers web page \cite{spaceresourcetech2024lhs1d}.

\begin{table}[h!]
\centering
\caption{Particle properties}
\label{tab:Sizes}
\begin{tabular}{lcc}
\hline
Property & LHS-1D & LMS-1D \\
\hline
Density (g/cm$^3$) & 2.8 & 3.1 \\
D10 ($\mu$m)       & 3.1 & 3.0 \\
D50 ($\mu$m)       & 5.5 & 8.8 \\
D90 ($\mu$m)       & 9.4 & 19.2 \\
SSA (m$^2$/g)      & 2.1 & 2.8 \\
\hline
\end{tabular}
\end{table}

\subsubsection{Thermoplastic Binder System}

Although the thermoplastic binder system serves only as a temporary vehicle in  $CF^3$, it exerts a significant influence on the overall process and, consequently, on the final product's quality. It must guarantee the homogeneous distribution of the powder, a low viscosity of the feedstock, and must provide sufficient filament flexibility. Additionally, it has to keep the powder particles in their shaped form until the sintering phase. Furthermore, the binder must be completely removable without leaving any residues in the manufactured part. In order to meet these comprehensive requirements, the thermoplastic is comprised of four components. Poly(methyl methacrylate) (PMMA, Degalan G7E, Roehm GmbH, Darmstadt, Germany) functions as the backbone polymer, thereby providing strength to the printed parts during the first debinding step and to the filaments. The low molecular weight base and water-soluble polymer polyethylene glycol (PEG 4,000, C. Roth GmbH Co. KG, Karlsruhe, Germany) provides low viscosity. It is removed in the first debinding step to generate open porosity to improve the subsequent thermal debinding. Acetyltributyl citrate (ATBC, Sigma Aldrich, St. Louis, USA) is a widely used plasticizer which provides flexibility to the filaments. Lauric acid (LA, Sigma Aldrich, St. Louis, USA) functions as a dispersant to enhance the flow properties of the feedstocks. Additionally, it improves the flexibility of the filaments. The properties of the used polymers and additives are listed in Table \ref{tab:BinderProp}. The density was measured using helium pycnometry (AccuPyc II 1340, Micromeritics Instr. Corp., Norcross, GA, USA). The thermal behavior was analyzed using thermogravimetric analysis (TGA) and differential scanning calorimetry (DSC). These analyses were performed using the Netzsch STA 449 F3 Jupiter (Netzsch GmbH \& Co. KG, Selb, Germany) in synthetic air. The TGA-DSC measurements were used to derive the softening and decomposition temperatures.

\begin{table}[h!]
\centering
\caption{Properties of the binder components used (TS: softening temperature, TD: decomposition temperature)}
\label{tab:BinderProp}
\begin{tabular}{lccccc}
\hline
Component & Density (g/cm$^3$) & MW (g/mol) & TS ($^\circ$C) & TD ($^\circ$C) \\
\hline
PMMA G7E     & 1.18 & 159{,}000$^{\mathrm{V}}$     & 106  & 252 \\
PEG 4,000    & 1.22 & 3{,}500--4{,}500$^{\mathrm{V}}$ & 55   & 209 \\
Lauric Acid  & 0.95 & 200$^{\mathrm{V}}$          & 50   & 184 \\
ATBC         & 1.05 & 402$^{\mathrm{V}}$          & -80$^{\mathrm{V}}$ & 226 \\
\hline
\end{tabular}

\vspace{0.5em}
\small{V: Vendor’s data sheet.}
\end{table}

\subsubsection{Feedstock Compositions}
Achieving high densities of the samples after sintering with minimal shrinkage requires that the feedstocks exhibit a high solid content. However, a high powder content leads to increased interaction between the powder particles and thus to an increase of the viscosity of the feedstocks. Additionally, it can potentially reduce the flexibility of the filaments. Therefore, a powder content of 50 vol.\% was selected to reconcile both objectives. The composition of the binder was almost identical for both feedstocks, with two exceptions: the proportions of lauric acid and PEG 4000 differed. The proportion of lauric acid is dependent on the SSA of the powder and was set at 4.4~mg/m$^2$ to guarantee complete particle surface coverage. Subsequently, the calculated value for lauric acid was deducted from the base polymer PEG's content.

\begin{table}[h!]
\centering
\caption{Overview of the feedstock compositions investigated}
\label{tab:FeedstockComp}
\begin{tabular}{lcc}
\hline
Component & LHS & LMS \\
\hline
Powder (vol.\%)        & 50.0 & 50.0 \\
PMMA G7E (vol.\%)      & 20.0 & 20.0 \\
PEG 4000 (vol.\%)      & 21.1 & 20.4 \\
ATBC (vol.\%)          & 7.5  & 7.5 \\
Lauric acid (vol.\%)   & 1.4  & 2.1 \\
\hline
\end{tabular}
\end{table}

\subsection{Compounding and Capillary Rheology}
The compounding process was carried out on a torque recording mixer-kneader (W50-EHT, Brabender GmbH, Duisburg, Germany). The blade's rotational speed was set to 45 rotations per minute (rpm), which is equivalent to a shear rate of 3 to 54~1/s. The compounding process was conducted at a temperature of 170~°C for a duration of two hours. The temperature was determined by the glass transition temperature of the PMMA and the size of the PMMA granules. Rheological characterization was carried out using a high-pressure capillary rheometer (Rheograph 25, Göttfert Werkstoff-Prüfmaschinen GmbH, Buchen, Germany) with a capillary length of 30 mm and a diameter of 1 mm. The range of the investigated shear rate was 1 to $5\cdot10^3$~1/s at three different temperatures: 120~°C, 140~°C, and 160~°C. The Weissenberg-Rabinowitsch correction was applied to correct the shear rate and thus the viscosity.

\subsection{Extrusion and Fused Filament Fabrication}
Subsequent to compounding and rheological measurements, the feedstocks were extruded into filaments by using a single screw filament extruder (Noztek pro HT, Noztek, Shoreham, UK). The temperature was set to 85~°C and the chosen nozzle diameter was 2.95~mm. Due to the extruder's design, the filament diameter was measured at 2.87~mm, which closely matched the target value of 2.85~mm. The filaments were then wound onto a spool by using a winder (Noztek Filament Winder 1.0, Noztek, Shoreham, UK).

\begin{figure},
    \centering
    \includegraphics[width=1\linewidth]{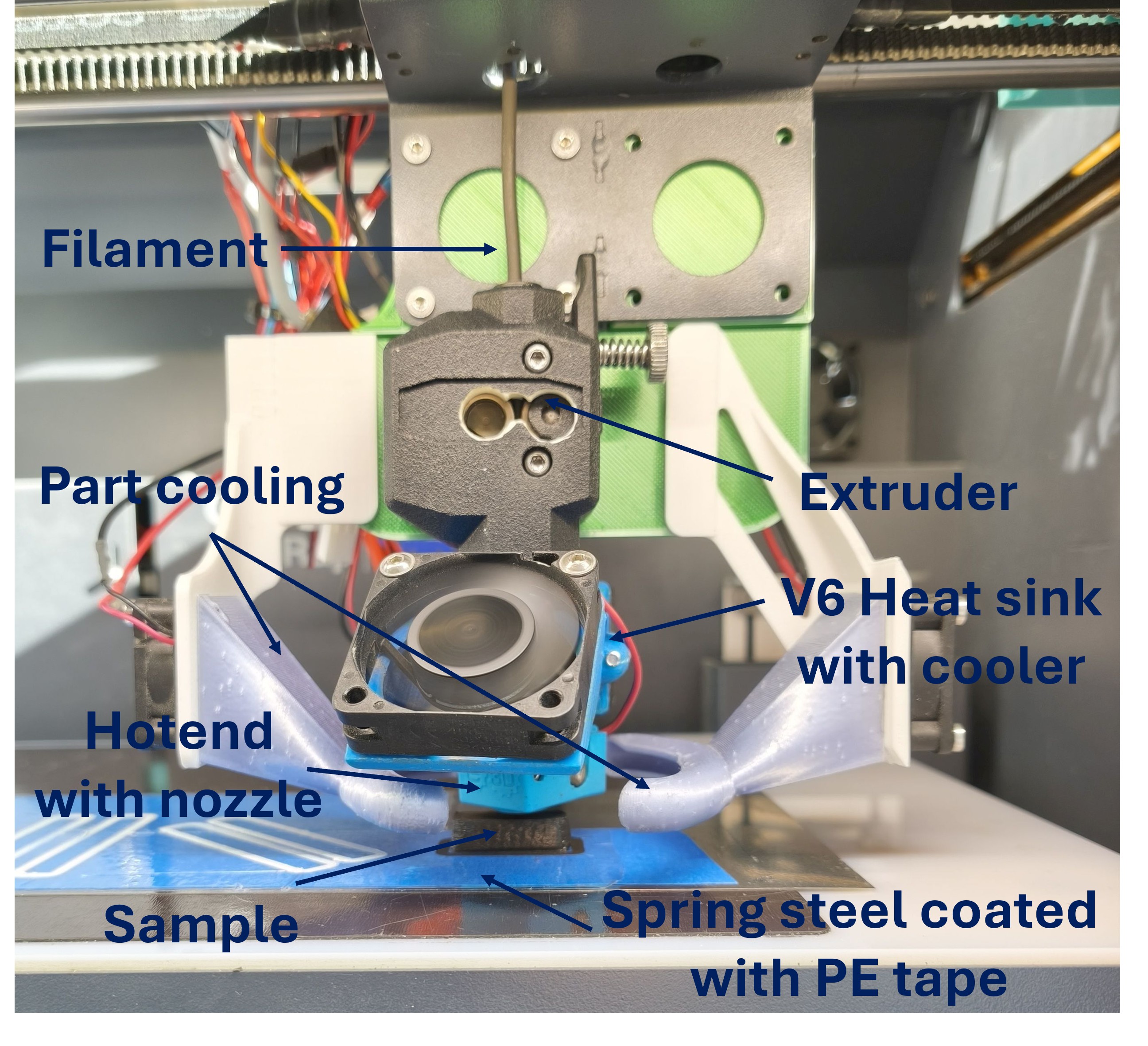}
    \caption{Modified print head x350pro with additional part cooling. Filament is inserted into the extruder, melted in the hot end, and deposited on a PE tape coated spring steel sheet.}
    \label{fig:Fig1}
\end{figure}

\begin{figure}
    \centering
    \includegraphics[keepaspectratio,width=0.7\linewidth]{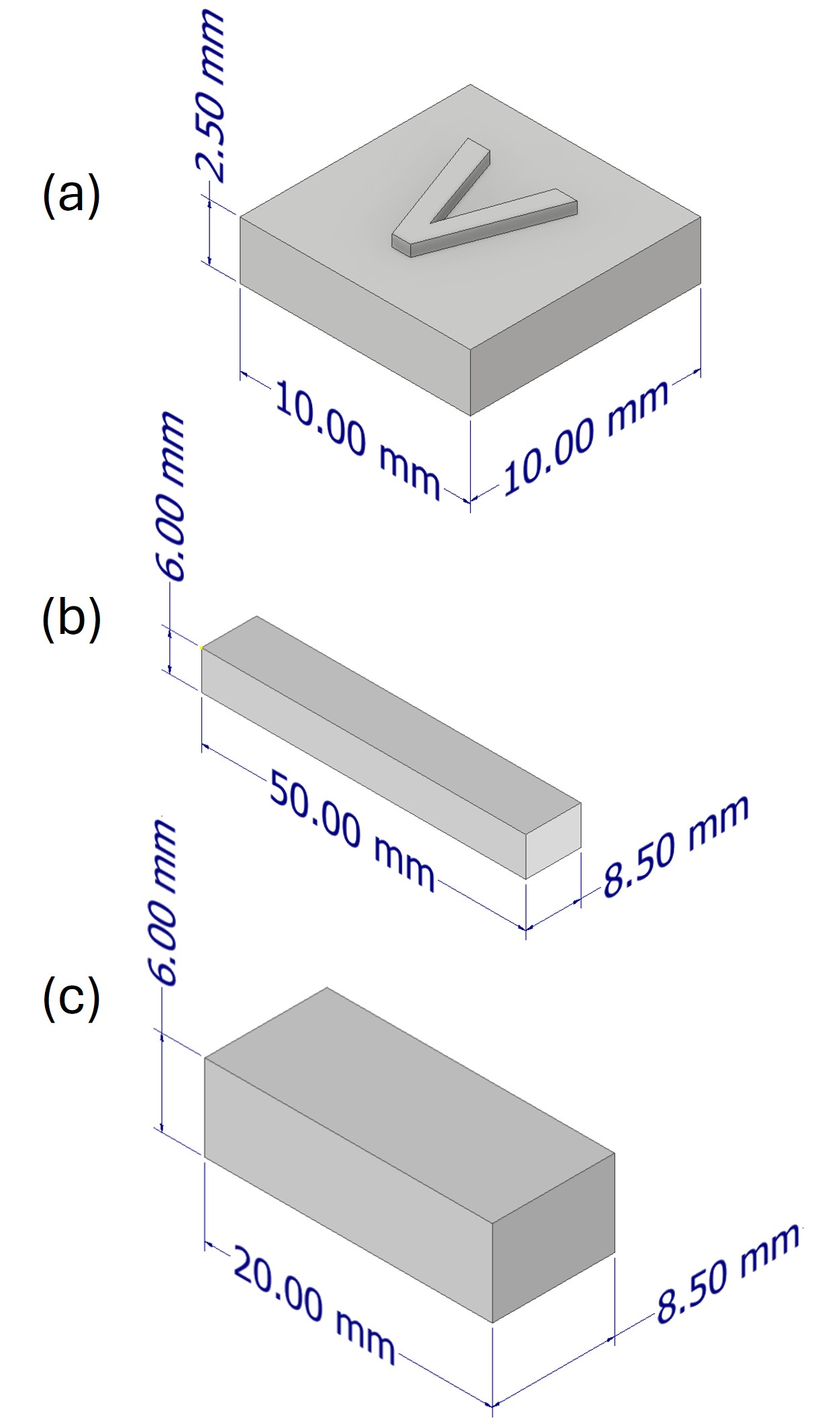}
    \caption{Dimensions of the samples used (a) cube, (b) bending and (c) hardness.}
    \label{fig:Fig2}
\end{figure}

Printing was carried out on a modified FFF printer (German RepRap x350pro, Feldkirchen, Germany). The printhead is illustrated in Figure \ref{fig:Fig1}. The original extruder model has been replaced by a Bondtech QR Extruder (Värnamo, Sweden), equipped with Dual-Drive technology and an E3D V6 Hotend designed for 2.85~mm filaments (Oxfordshire, UK). In order to optimize the adhesion and removal of the printed components, the print bed was covered with PE-coated spring steel. To enhance the accuracy of the parts, part cooling was installed. Ultimaker Cura (V 5.4.0) was used for slicing. Twenty cuboid specimens were printed from each of the two feedstocks to investigate their sintering behavior. In addition, three geometry (b), and three geometry (c) specimens were printed for each of the two feedstocks. The dimensions of the specimens are depicted in Figure \ref{fig:Fig2}. The printing parameters are listed in Table \ref{tab:PrintPara}.\\

\begin{table}[h!]
\centering
\caption{Overview of the printing parameters used}
\label{tab:PrintPara}
\begin{tabular}{lccc}
\hline
Parameter & Cube & Bending & Hardness \\
\hline
Infill density        & 105 \%   & 105 \%   & 105 \% \\
Nozzle size           & 0.4 mm   & 0.8 mm   & 0.8 mm \\
Temperature           & 160 $^\circ$C & 160 $^\circ$C & 160 $^\circ$C \\
Infill overlap        & 0.2 mm   & 0.2 mm   & 0.2 mm \\
Printing speed        & 8 mm/s   & 8 mm/s   & 8 mm/s \\
Number of walls       & 2        & 1        & 1 \\
Layer height          & 0.1 mm   & 0.1 mm   & 0.1 mm \\
Infill pattern        & Rectilinear & Rectilinear & Rectilinear \\
Infill angle offset   & 0$^\circ$/90$^\circ$ & 45$^\circ$/135$^\circ$ & 45$^\circ$/135$^\circ$ \\
\hline
\end{tabular}
\end{table}

\subsection{Debinding and Sintering}

Debinding was carried out in a two-step process. First, the samples were immersed in a water bath for 24 hours (cubes) or 48 hours (bending specimens) at 30~°C to remove the PEG. This step generates open pores to prevent debinding-related defects, such as blisters or cracks, during thermal debinding. The components were subsequently dried overnight in a vacuum drying furnace set at 30~°C to remove any residual water. Secondly, thermal debinding was conducted at a heating rate of 0.2~K/min up to 500~°C with dwell times of two hours at 180 °C, 250 °C and 300 °C to remove the remaining polymers (HT5/28, Carbolite, Neuhausen, Germany). Finally, the cuboid samples were sintered at temperatures of 1100~°C, 1130~°C, 1150~°C, and 1200~°C. The temperatures were derived from DSC measurements, which can be found in \cite{gupta2024liquid, sutherland2025volatile}. Subsequently, the bending and compression specimens were sintered at the temperature that yielded optimal results. For all samples, a heating rate of 3 K/min and a sintering time of 4 hours were selected (HTF17/5, Carbolite, Neuhausen, Germany)

\subsection{Characterization of the sintered samples}

\subsubsection{Non-destructive measurements}
The density of the sintered samples was measured by employing the Archimedes principle (Secura 225D-1S equipped with YDK 01, Sartorius Lab Instruments GmbH \& Co. KG, Göttingen, Germany). The calculation of the relative (envelope) density was based on the measured pycnometer density of the regolith powders.

To get an overview of the volume density of the printed parts after the sintering process, high resolution computed tomography (CT) scans of the samples were performed. For this, a Phoenix Nanotom 160NF with a reconstruction software by General Electric (GE) was utilized. The samples were mounted so that the axis of rotation corresponded to the x-printing direction.

Non-destructive ultrasonic time of flight measurements were conducted along the longitudinal axis of the sintered specimens. The measurement system comprised a digital storage oscilloscope with an integrated arbitrary waveform generator (Pico Technology), a high-speed bipolar power amplifier (HSA 4011, NF Corporation), and a pair of longitudinal piezoelectric transducers. The excitation signal is a half-sine with a center frequency of 1~MHz.
The ultrasound measurement can be used to determine the P-wave modulus, $M$, via a time of flight measurement of a pressure wave. For porous media with little porosity the modulus is calculated according to Eq. \ref{eq:M} \cite{matsushima2024joint}. Here $c$ is the speed of sound, $\rho$ the material's bulk density and $\rho_\mathrm{rel}$ the relative density of material. The densities can also be used to express the envelope density, $\rho_\mathrm{env}$,  according to  $\rho_\mathrm{env} = \rho \cdot \rho_\mathrm{rel}$. Furthermore the P-wave modulus is connected to the Young's modulus, $E$, and the Poisson ratio, $\nu$, via Eq. \ref{eq:YfM} \cite{gassmann1951uber}. The tests were conducted under atmospheric lab conditions at standard temperature. 

\begin{equation}
    \label{eq:M}
    M = c^2\cdot\rho\cdot\rho_\mathrm{rel} = c^2\cdot\rho_\mathrm{env}
\end{equation}

\begin{equation}
    \label{eq:YfM}
    E = M(1+\nu)(1-2\nu)/(1-\nu)
\end{equation}

\subsubsection{Destructive measurements}

For the investigation of the hardness, printed samples of LMS and LHS with the dimensions displayed in figure \ref{fig:Fig2}(c) were embedded in cold embedding agent VariDur™~3000 by Buehler Ltd. Subsequently, the samples were ground with diamond discs up to 8~$\mu$m and polished with water based diamond polishing detergents 6~$\mu$m, 3~$\mu$m, 1~$\mu$m and 0.5~$\mu$m for a high-quality surface finish.
Hardness measurements were conducted with an innovatest NEMESIS~9100 universal hardness tester according to the ISO~6507-1 standard for vickers indentation geometries in metallic materials \cite{ISONORMVICKERS,ULLNER2001439} with a load of 5~kgf (HV5). The indents were placed on the surface in a matrix of 2~x~19 with a distance of 0.8~mm between the indents and the edges, while the average diameter of an indent is around 0.15~mm.

Bending tests were carried out with a 3-point-bending test set-up (UTS10, Zwick Roell, Ulm, Germany). The tests were conducted at a load rate of 0.5~mm/min, a load cell of 2.5~kN (Xforce HP 2.5~kN) and a support span of 40~mm. The tests were conducted under atmospheric lab conditions at standard temperature.\\

\section{Results and Discussion}
\subsection{Compounding and capillary rheology}
\begin{figure}
    \centering
    \includegraphics[width=1\linewidth]{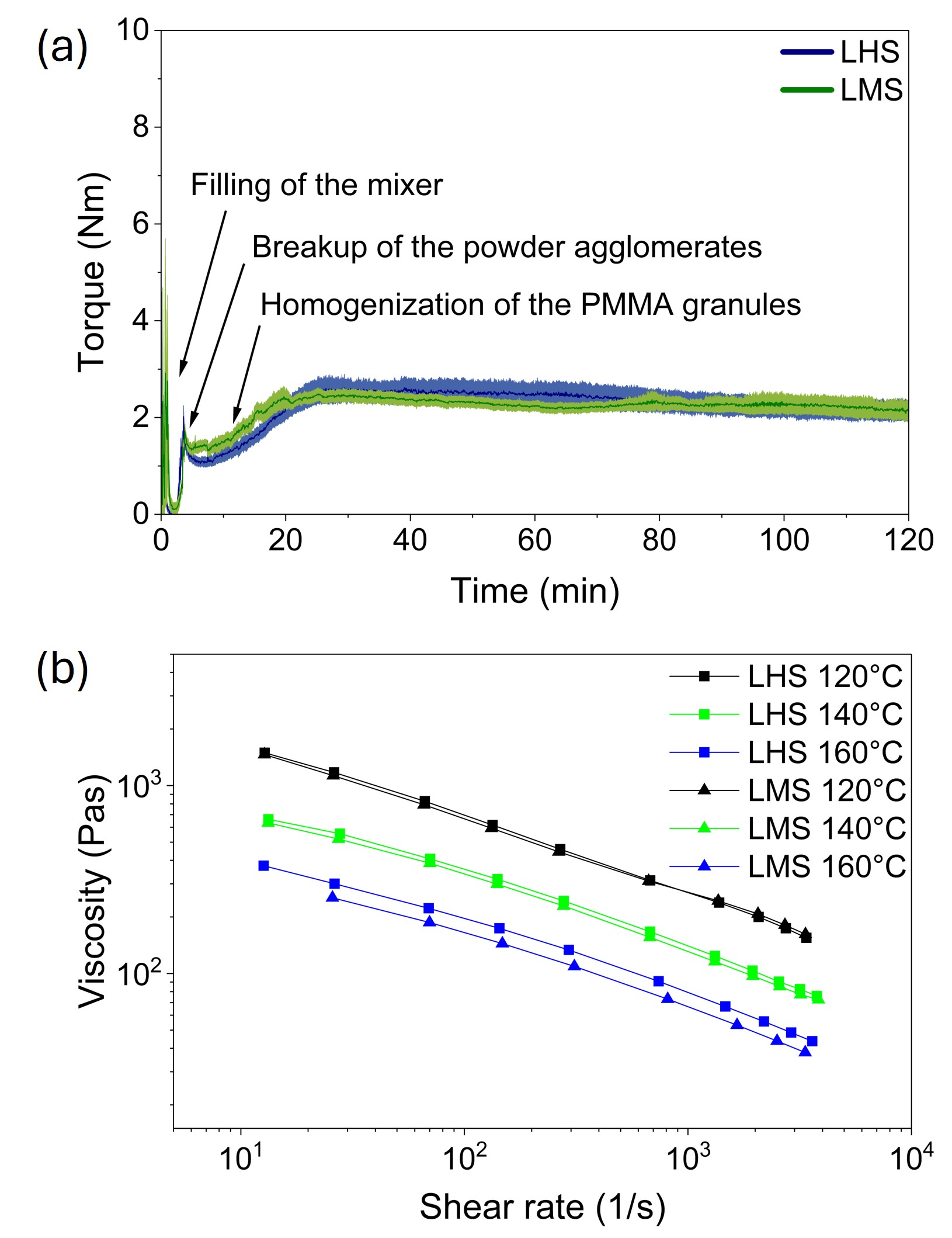}
    \caption{(a) Compounding of the two feedstock at 170 °C and at constant shear rate of 45 rpm, (b) capillary rheology of the two feedstocks at 120 °C, 140 °C, and 160 °C. No significant differences were observed between both feedstocks.}
    \label{fig:Fig3}
\end{figure}

Figure \ref{fig:Fig3} (a) illustrates the recorded time-dependent torque curves during compounding. As outlined in \cite{Hanemann2011StearicAcid}, the torque curve during compounding is typically divided into three phases: the filling phase, the mixing phase, and the equilibrium phase. During the initial phase, all components are filled into the mixing chamber. In the second phase, particle agglomerates break and friction between the regolith particles occurs. This resulted in a slight and brief increase in torque. Additionally, a subsequent rise in torque after the peak was evident. Previous work has shown that this occurrence can be attributed to the liquefaction and the integration of the relatively large PMMA granules (with a diameter of 3~mm) into the feedstock \cite{zurn2024development}. Following the integration of the PMMA granules and the breakup of the particle agglomerates, the particles are wetted by the organic binder components. In the final phase, an equilibrium between agglomeration and deagglomeration occurs, which results in a relatively constant torque. Due to the high similarity between the two powders, no significant differences could be observed between the two regolith simulants. The shear dependent viscosity at three different temperatures is depicted in Figure \ref{fig:Fig3} (b). As expected, both of the feedstocks exhibited shear-thinning behavior, a typical characteristic of thermoplastic polymers. Additionally, the viscosity decreases with increasing temperature due to the enhanced mobility of the polymer chains. A slight discrepancy was observed between the two feedstocks at 140~°C and 160~°C. Due to the higher mobility of the polymer chains, the influence of the friction of the powder particles increases. LMS exhibits a slightly higher particle size, particularly for d50 and d90, resulting in reduced friction between the particles. As stated in literature, the range of the shear rate for FFF is approximately between 40 and 450~1/s \cite{Venkataraman2000FDC, Naranjo2023HybridFeedstock}. Within this range, both feedstocks maintain a viscosity below $2\cdot10^3$~Pas at all analyzed temperatures. This is a reliable indicator of the feasibility of processing the feedstock.

\subsection{Fused Filament Fabrication}
\begin{figure}
    \centering
    \includegraphics[width=1\linewidth]{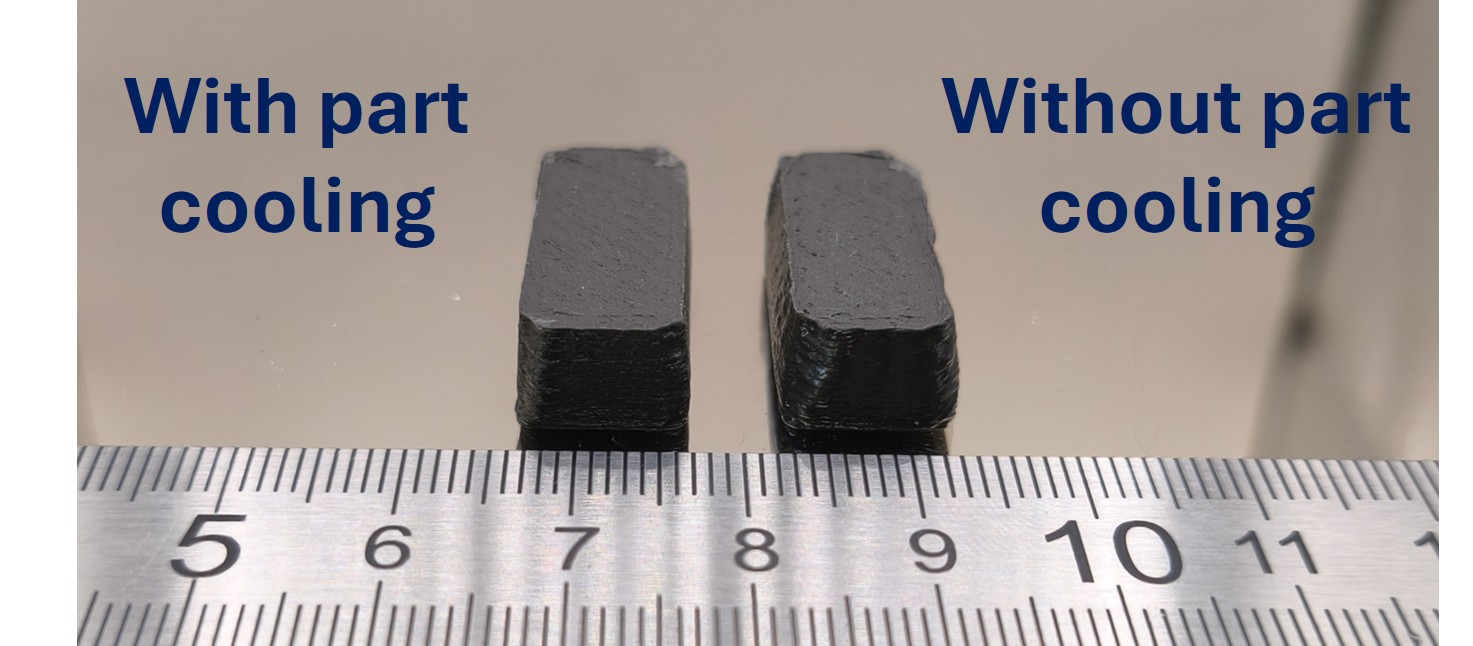}
    \caption{Dimension stability of samples with and without part cooling (LMS). Showing that part cooling retains shape better than slow cooling.}
    \label{fig:Fig4}
\end{figure}

Both filaments demonstrated excellent flexibility, enabling facile unwinding from the spool. Consequently, no filament failure was observed during printing. The printing of samples was possible at 120~°C, 140~°C, and 160~°C. However, at 120~°C, there was occasional occurrence of brief nozzle clogging, which resulted in defects in the samples. A similar, though less frequent, occurrence was observed at 140~°C when part cooling was activated. As part cooling plays a critical role in the printing of parts measuring more than 2~mm in height (Figure \ref{fig:Fig4}), the printing temperature was elevated to 160~°C. No problems occurred at this temperature.\\

\subsection{Debinding and Sintering}

\begin{figure}
    \centering
    \includegraphics[width=1\linewidth]{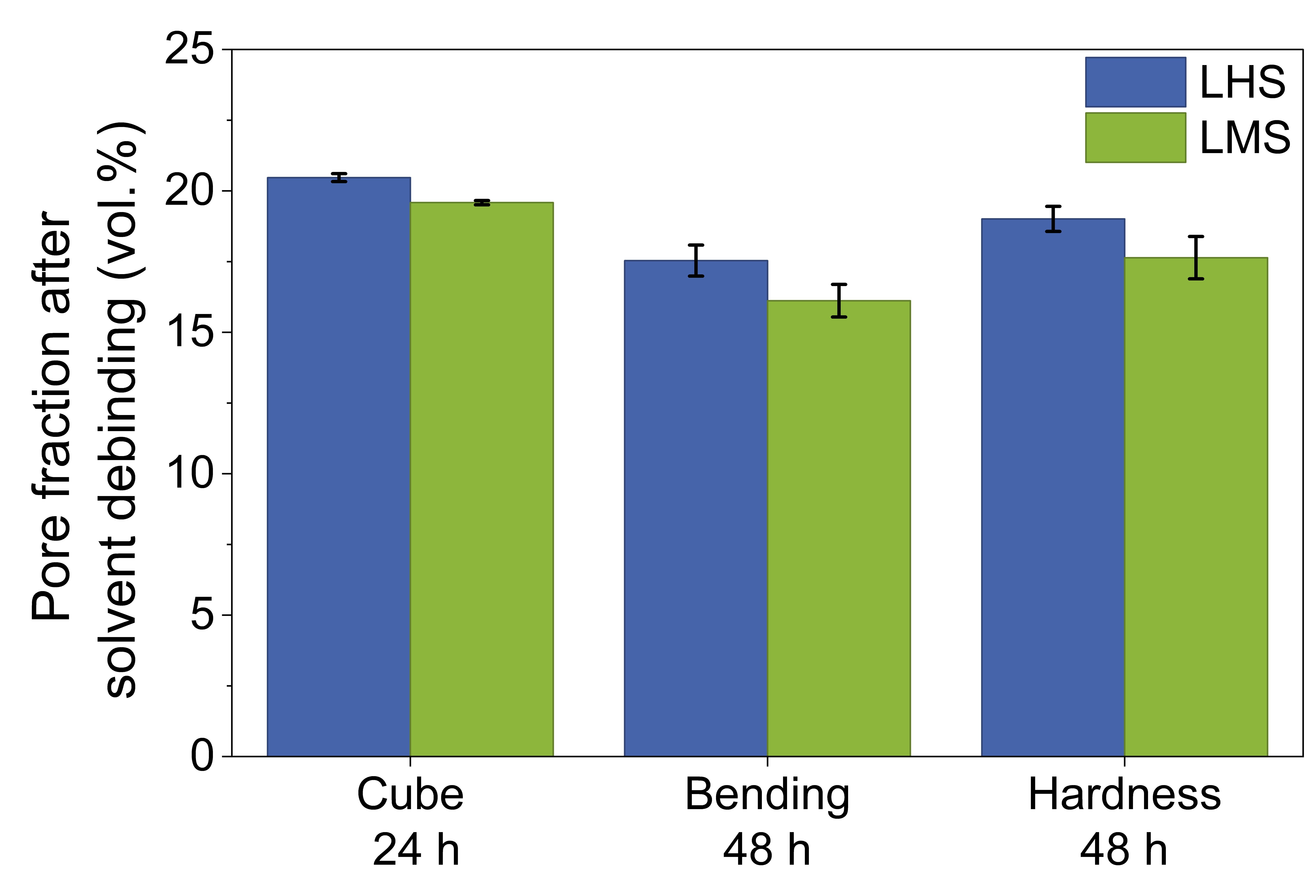}
    \caption{Pore fraction in the samples after solvent debinding in water at 30 °C for 24 h and 48 h.}
    \label{fig:Fig5}
\end{figure}

The debinding process was carried out in a two-step process. First, the PEG was dissolved in a water bath at 30~°C for 24 hours (cube), or 48 hours (bending specimens), respectively. Figure \ref{fig:Fig5} shows the pore fraction in the samples after the first debinding step. The small cubes exhibited the highest pore fraction, followed by the hardness specimens and the bending specimens. The results demonstrate that the debinding rate is influenced by diffusion processes occurring within the component. The time required for debinding is directly proportional to the squared value of the sample thickness, resulting in faster debinding rates for smaller samples \cite{German1997InjectionMolding}. The difference between both feedstocks is likely attributable to the slightly lower PEG content in the LMS feedstock.\\

\begin{figure}
    \centering
    \includegraphics[width=1\linewidth]{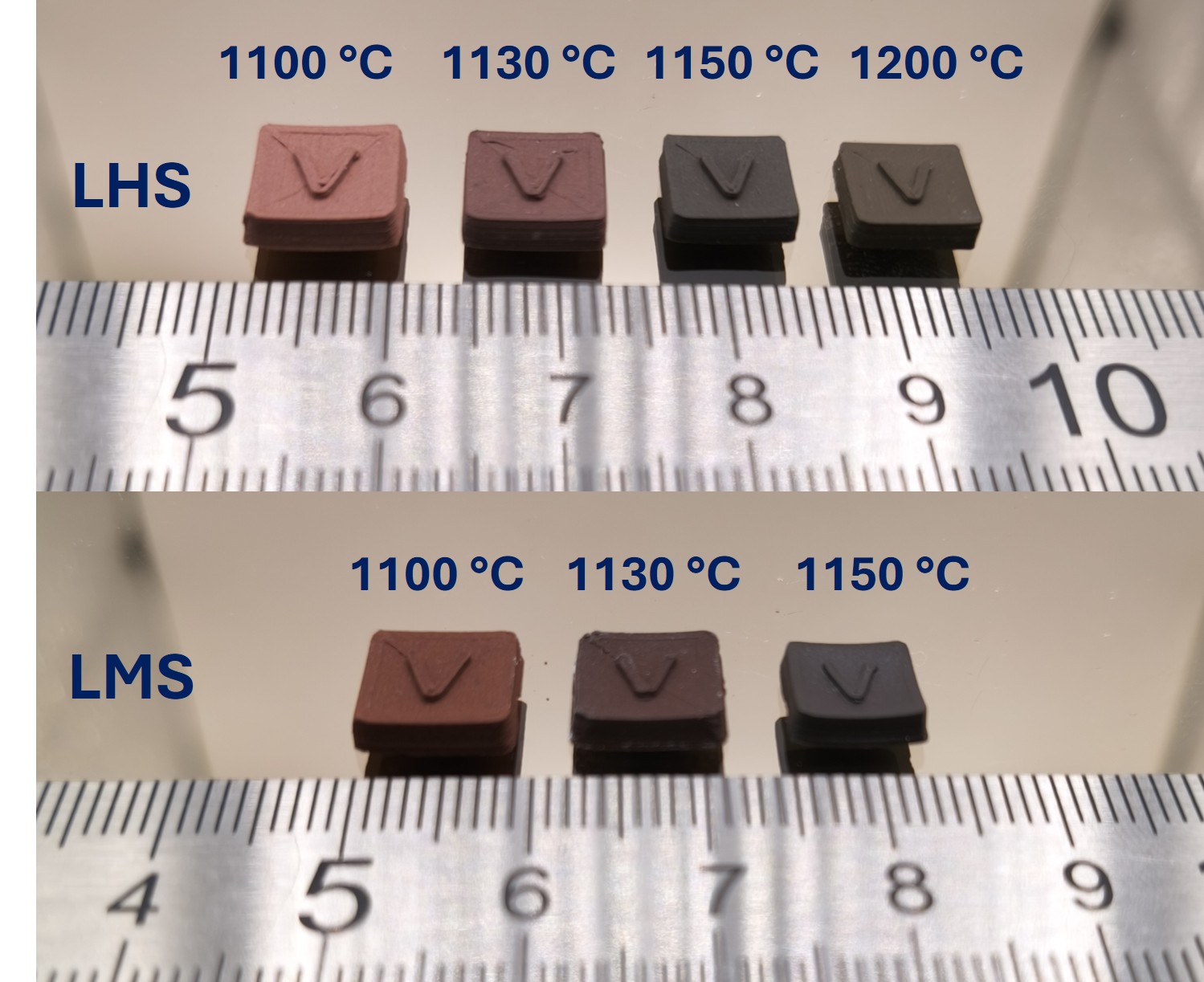}
    \caption{Images of cubes sintered at different temperatures for 4 hours. The LMS samples that were sintered at 1200 °C showed no dimensional stability and melted. Clear shrinkage is observable as temperature increases.}
    \label{fig:Fig6}
\end{figure}

Figure \ref{fig:Fig6} displays the cubes sintered at different temperatures for a duration of four hours. At 1100~°C, the samples demonstrate a fragile and crumbly behavior, making them susceptible to grinding with minimal force. As the temperature increases, the samples exhibit a shift towards shrinkage and darkening. While samples made of LHS almost showed no warping even at high temperatures, components made from LMS tended to warp, in particular at 1150 °C. This is likely attributable due to the onset of melting in parts of the LMS samples \cite{sutherland2025volatile}, which resulted in partially sticking to the sinter base. Furthermore, the sample's partial melting caused its edges to become rounded. At 1200 °C, the LMS samples melted and flowed in the porous sinter base, making it impossible to remove them. According to Sutherland et al., this is due to the melting of more parts in the material, which occurs at 1193 °C \cite{sutherland2025volatile}. A similar behavior was reported by Gupta et al. \cite{gupta2024liquid}. They suggested that the reduced anorthosite content is responsible for this behavior, as anorthosite plays a crucial role in preserving structural integrity during sintering.\\

\begin{figure}
    \centering
    \includegraphics[width=1\linewidth]{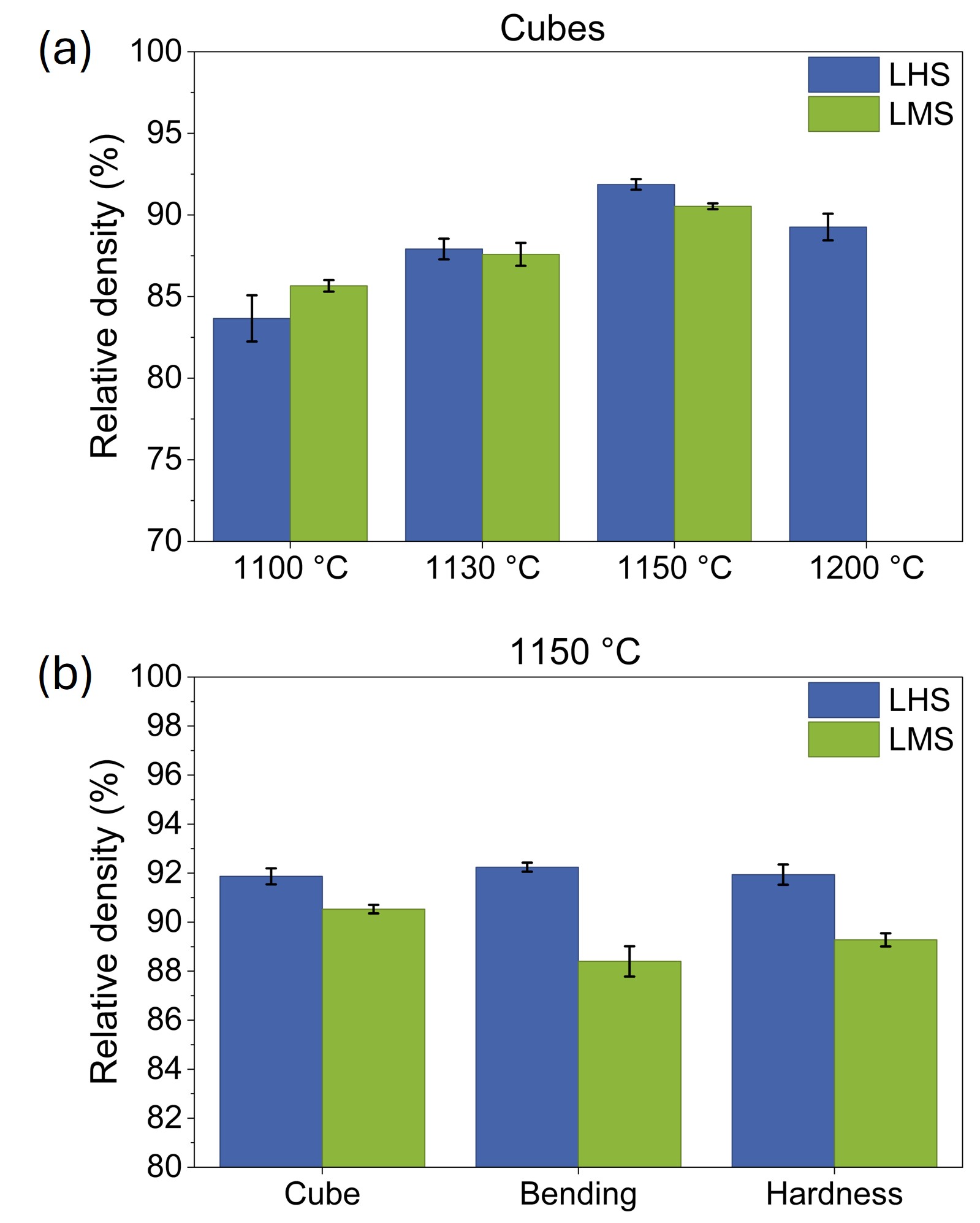}
    \caption{(a) Relative density of the cubes at different sintering temperatures with a sintering time of 4 hours; (b) relative density of the cubes, the bending specimens and the hardness specimens with a sintering temperature of 1150 °C and a sintering time of 4 hours.}
    \label{fig:Fig7}
\end{figure}

The limited shrinkage observed at lower sintering temperatures suggests insufficient densification, which is confirmed by the relative density measurements shown in Figure \ref{fig:Fig7}a. At 1100 °C, the relative density of both LHS and LMS remained below 86~\%. The slightly higher density observed for LMS can likely be attributed to its larger SSA, which enhances the driving force for sintering and promotes densification. The relatively large standard deviation observed for LHS is mainly caused by one sample that likely contained a print-related defect. Increasing the sintering temperature to 1150 °C resulted in a substantial increase in relative density, reaching approximately 91.9~\% for LHS and 90.5~\% for LMS. This improvement can be attributed to enhanced diffusion and mass transport at elevated temperatures. In contrast to the behavior observed at 1100 °C, LHS exhibited higher relative densities than LMS. This difference became more pronounced with increasing temperature. One possible explanation is the formation of a connected, highly viscous liquid phase in LMS due to the softening or partial melting of the glass-rich basalt fraction. This liquid phase may promote pore closure and thereby trap residual air or gases released from volatile constituents within the specimens. Upon further heating, the trapped gases expand, while their escape is increasingly hindered by the densified surface and the reduced open-pore connectivity. Consequently, pore growth and bloating  occur, resulting in a lower relative density of LMS. This effect may be more pronounced in the larger hardness and bending specimens because the longer gas-transport paths and lower surface-area-to-volume ratio could impede gas release. CT-images and a light microscopy image of the pores can be seen in the following sections.

A comparison of the relative densities achieved in this study with values reported for sintered LHS and LMS specimens in the literature is challenging. This is due to the limited use of those lunar simulants and the rarity of reported relative density measurements. To the authors’ knowledge, only one relevant study was identified, in which nearly full densification was achieved using spark plasma sintering (SPS) \cite{laot2021additive}. While SPS enables the production of highly dense components, it is less suitable for the cost-effective and simple fabrication of geometrically complex parts. Nevertheless, the relative densities achieved in the present work are considerably higher than those reported for most additively manufactured lunar regolith simulants. Altun et al. reported relative densities of approximately 56~\% for EAC-1A processed by vat photopolymerization \cite{altun2021additive}. Using the same additive manufacturing technology, Wang et al. achieved relative densities of up to 95~\% for GUG-1A after milling the powder to reduce the particle size and improve sintering activity \cite{wang2023optimized}. Goulas et al. obtained relative densities of about 56~\% for JSC-1A fabricated by selective laser melting \cite{goulas2019mechanical}, while components produced from JSC-1A via binder jetting reached approximately 87~\% relative density \cite{taylor2018sintering}. These results demonstrate that the CF³ process is capable of producing lunar regolith components with densities that are competitive with, or superior to, most other additive manufacturing approaches reported in the literature.

\subsubsection{Computed Tomography}
\begin{figure}[htbp]
    \centering
    \includegraphics[width=1\linewidth]{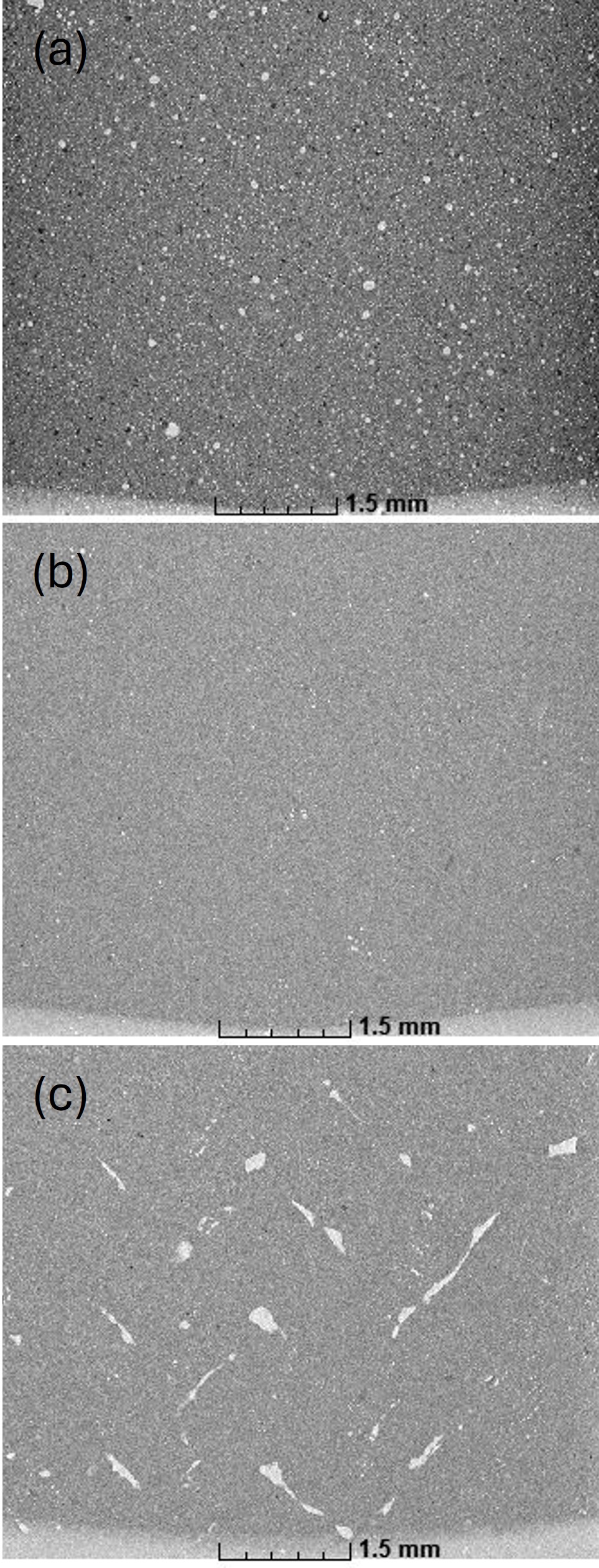}
    \caption{CT-images of LMS and LHS bending samples sintered at 1150 °C for 4 h in oxygen: (a) LMS: Homogeneous volume with small pores depicted in white; (b) LHS: Homogeneous volume with small pores depicted in white; (c) LHS: Infill inter-path defects depicted in white.}
    \label{fig:LHS_void}
\end{figure}

Consistent with the relative density measured, CT imaging revealed small and finely distributed pores in LMS samples (Figure \ref{fig:LHS_void}a). This is likely attributable to the softening or partial melting of the glass-rich basalt fraction and the trapping of gas, as described in the previous subsection. In contrast, the LHS samples exhibited a largely homogeneous microstructure containing only a limited number of small pores (Figure \ref{fig:LHS_void}b). However, localized print-induced defects were detected in some layers in two of the three bending specimens, appearing as significant voids between the deposited strands (Figure \ref{fig:LHS_void}c). These regions indicate local under-extrusion relative to the extrusion rate prescribed by the slicer software. Possible reasons for this observation include temporary nozzle clogging by powder aggregates or agglomerates \cite{beran2018nozzle}, as well as extrusion-related issues resulting from grinding or buckling of the soft filament \cite{eickhoff2026influence}.

\subsection{Mechanical Characterization}

\subsubsection{Bending Experiments}

\begin{figure}[htbp]
    \centering
    \includegraphics[width=1\linewidth]{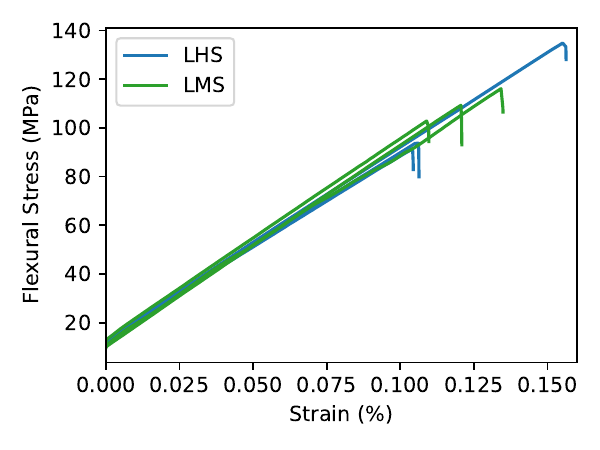}
    \caption{Stress-strain curves of the bending tests for all $CF^3$-sintered lunar simulant specimens.}
    \label{fig:all_bending}
\end{figure}

The flexural performance of the samples was tested using three-point bending tests in accordance with ASTM C1161-18 (2023) \cite{astmc1161}. The measured values for Young's modulus ($E$), flexural strength ($\sigma_{\text{max}}$), and elongation at break ($\varepsilon_{\text{max}}$) are displayed in Figure \ref{fig:all_bending} and summarized in Table \ref{tab:Bending_tot}. The Highland simulant (LHS-1D) exhibited an average flexural strength of 106.7 MPa and a Young's modulus of 79.0 GPa. The Mare simulant (LMS-1D) showed a slightly higher average flexural strength of 109.7 MPa together with a higher modulus of 84.3 GPa. While all three LMS specimens displayed nearly identical mechanical properties, the LHS specimens showed noticeably larger scatter. This behavior is likely attributable to the large print-induced defects observed in two of the three LHS bending specimens, which probably acted as a stress concentrator and reduced the measured strength. All specimens fractured into two separate pieces during testing, indicating a predominantly brittle failure mechanism. This observation is consistent with the measured elongation at break values of only 0.122 \% for LHS-1D and 0.121 \% for LMS-1D, respectively.

A direct comparison with published data for additively manufactured and sintered lunar regolith simulants is challenging due to the limited amount of available mechanical characterization data. To the authors' knowledge, only one study reporting flexural strength values for additively manufactured regolith simulants was identified in the literature. Liu et al. successfully achieved DLP-processed CLRS-2 specimens, which demonstrated flexural strengths ranging from 60 to 130 MPa, depending on the particle size \cite{Liu2019DigitalLightProcessing}. Consequently, the results obtained in this work were also compared with other processing routes. For instance, GUG-1A specimens with a relative density of 81 \% reached flexural strengths slightly above 80 MPa, increasing to approximately 140 MPa at a relative density of 91 \% through the addition of TiO$_2$ in pressed and sintered samples \cite{cryst14020110}. Spark plasma sintered FJS-1 specimens achieved a considerably lower flexural strength of 38 MPa \cite{ZHANG20215209}.

Nevertheless, these results should be interpreted with caution, as only three specimens per simulant in geometry (b) (Fig. \ref{fig:Fig2}b) were available for testing. While the dataset is too limited for a statistically robust comparison, the measurements provide a promising first indication of the mechanical performance achievable with the proposed processing route.

\begin{table}[h]
\centering
\caption{Mechanical properties of the sintered LHS and LMS samples as measured by 3 point bending.}
\label{tab:Bending_tot}
\begin{tabular}{ |c|c|c| } 
\hline
Quantity & LHS & LMS\\
\hline
\hline
$E$ [GPa] & $79\pm2.9$ & $84.3\pm1.9$ \\ 
$\sigma_\mathrm{max}$ [MPa] & $106.7\pm20.1$ & $109.7\pm5.3$ \\ 
$\varepsilon_\mathrm{max}$ [\%] & $0.122\pm0.024$ & $0.121\pm0.01$  \\
\hline
\end{tabular}
\end{table}

\subsubsection{Ultrasonic P-Wave measurements}

The P-wave measurements resulted in moduli shown in Tab. \ref{tab:PWave_tot}. We expect no scattering on the pores in the system as the wavelength of the sound wave, $\lambda_c> 6.2$~mm, is larger than the pore size and no cracks fracturing the sample were visible. Using the moduli extracted from the 3 point bending test shown in Tab.~\ref{tab:Bending_tot} and Eq.~\ref{eq:YfM} the Poisson ratio is $\nu_\mathrm{LHS} = 0.244\pm0.021$ and $\nu_\mathrm{LMS} = 0.250\pm0.012$, for LHS and LMS respectively. The Poisson ratios, while distinct, overlap slightly, this could be caused by a non-ideal way of comparing the moduli and low statistics. Impulse Excitation Technique is likely to resolve the Poisson ratio of the sintered parts even better \cite{roebben1997impulse}. These values take the averaged sound speeds and densities under consideration and lie below the expected value of about 0.265 for basaltic glass \cite{su2025sound, liu2014abnormal}.

\begin{table}[h]
\centering
\caption{Mechanical properties of the sintered LHS and LMS samples as measured by ultrasound measurements.}
\label{tab:PWave_tot}
\begin{center}
\begin{tabular}{ |c|c|c| } 
\hline
Quantity & LHS & LMS \\
\hline
\hline
$c_0$[$m/s$] & $6235\pm 40$ & $6464 \pm 37$\\ 
$\rho$ [$g/cm^3$] & 2.616 & 2.7404 \\ 
$\rho_{rel}$ [-] & 0.922 & 0.884 \\
$M$ [GPa] & $93.8\pm1.2$ & $101.3\pm1.2$ \\
$E$ [GPa] & $79.0\pm1.0$ & $84.3\pm1.0$ \\

\hline
\end{tabular}
\end{center}
\end{table}

\subsubsection{Hardness}
\begin{figure}[htbp]
    \centering
    \includegraphics[width=1\linewidth]{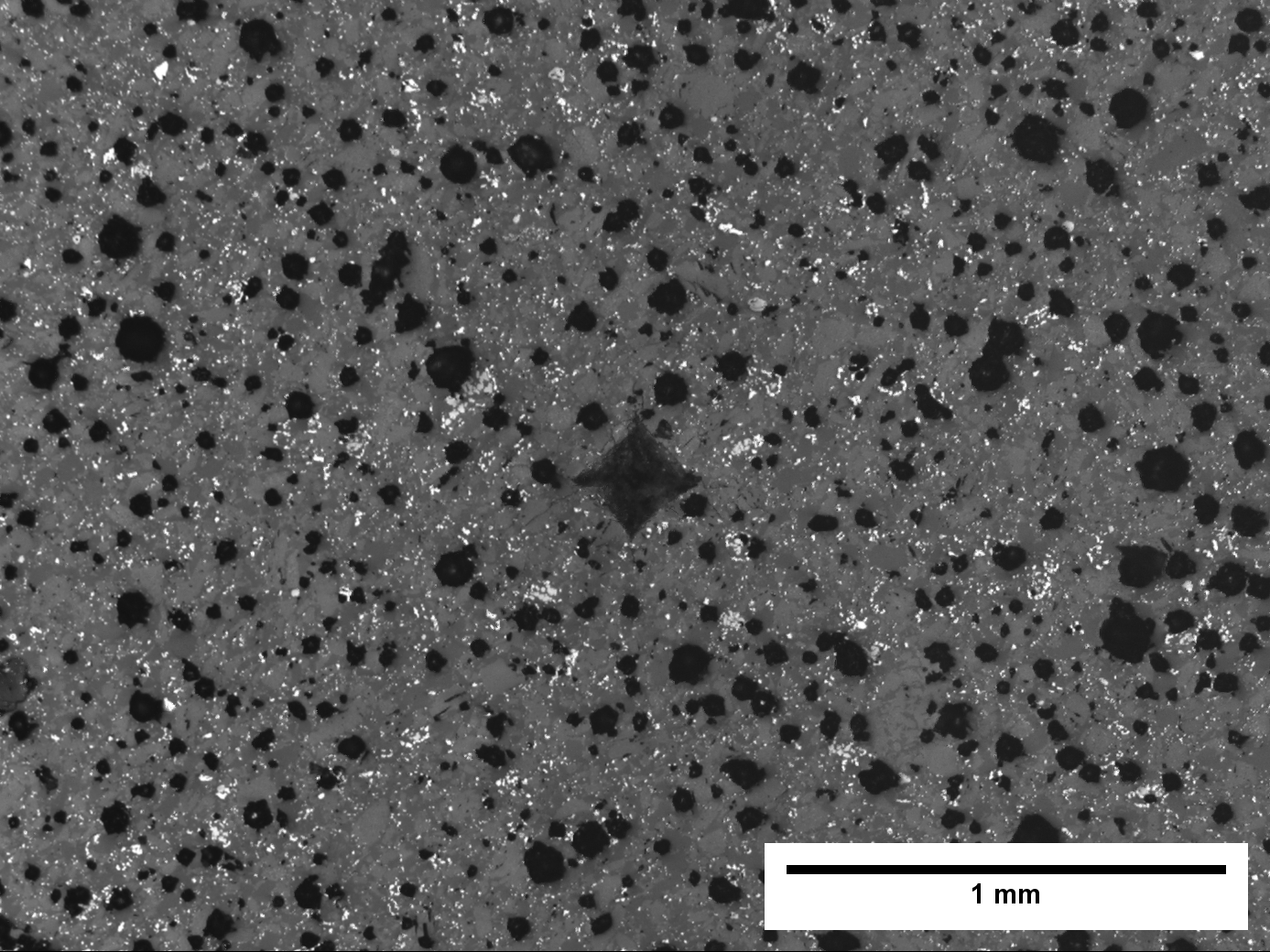}
    \caption{Light microscopy image of a Vickers hardness indentation in the center of a LMS surface.}
    \label{fig:Hard}
\end{figure}

To determine the hardness, a study was first carried out using different HV (vickers hardness in kgf) values to establish the category of the sample hardness.
At HV1 and HV2, the indentations left by the vickers pyramid were barely discernible, at HV3 they could be roughly discerned, and from HV10 onwards the problem of too much material build-up at the edges of the indentations and collapsed indents appeared, so that the indentation could once again not be properly identified. For the final hardness measurements, a force of HV5 was applied. HV5 produced imprints with clear edges. Figure \ref{fig:Hard} shows an HV5 indentation in a LMS surface with clearly recognizably edges and fractures propagating from the indent into the material.

However, the surface of the tested samples is highly micro-porous. This complicates the evaluation of the exact geometries of the hardness impressions. Pores at the middle or edges of the diamond-shaped indentations as well as the collapse of imprint corners and edges can obstruct the recording of data for individual points, as data acquisition of hardness is an optical method.

The hardness data revealed no effect of the position along the x-axis due to possible shrinkage and stresses introduced during the building or sintering processes on the hardness values. The values remain constant within a range of 400-500 HV5, which can be converted to 4-5 GPa \cite{ye2026three}, for both samples. Table \ref{tab:hardness_numbers} shows the hardness values of both the LMS and LHS samples and the corresponding standard deviation. \\

\begin{table}[h]
\centering
\caption{Hardness of LHS and LMS samples.}
\label{tab:hardness_numbers}
\begin{tabular}{ |c|c|c| } 
\hline
Hardness & LHS & LMS\\
\hline
\hline
$HV5$ [GPa] & $4.76\pm0.58$  & $4.22\pm0.52$ \\ 
\hline
\end{tabular}
\end{table}

As the results of ceramic hardness measurements are load dependent \cite{nastic2015instrumented} and a higher load leads to lower hardness, it is crucial to compare our data to data obtained with a HV5 test. In comparison to $Al_2O_3$ with  14.3~GPa hardness, its HV5 hardness is significantly lower \cite{csehovaaa2010indentation}. 

Figure \ref{fig:Hard} also shows that the polished surface of our sample is highly micro porous. According to Tang, this also has a significant influence on the hardness \cite{tang2013effect}. Whilst the hardness of microporous surface remains very high under low loads, it saturates at a lower value under higher loads and with higher porosity, the standard deviation also increases \cite{tang2013effect}. This explains the high standard deviation of about 12 \%, as our force was almost 50~N. Furthermore, the difference in hardness is thought to be due to the difference in density, as the LHS showed a higher density than the LMS at a sintering temperature of 1150 °C.

\section{Conclusion}
\label{Sec:Conclusion}

In this study, a new processing route for the fabrication of regolith components was introduced and successfully applied. $CF^3$ in combination with partly water-soluble binder systems enables a cost-effective and safe way towards printing high-performance parts on the Moon.

The $CF^3$ LMS and LHS regolith samples were characterized mechanically, via rheology, bending and hardness tests, and non-destructively via ultrasonic, Archimedes and CT measurements.  Rheologically the feedstock showed the expected shear-thinning behavior for additive manufacturing feedstocks. The resulting samples show very high relative densities of up to 92 \%, high flexural strengths of up to 110~MPa, and Young's moduli of up to 84~GPa with Poisson ratios on the order of 0.25. While LMS samples were measured to be the stronger and stiffer, LHS samples are significantly denser. The difference in density also leads to a difference in hardness, as LHS is the harder sample. CT scans revealed production defects along the infill patterns of the printed samples at the bottom of the samples.

Future work will focus on improving the sintering base and printing parameters as well as an increase of regolith content in the feedstock. Along with the increase in regolith content trials will also be carried out on the use of PHA as a polymeric backbone, as it can be grown by bacteria on the Moon with organic waste.

\begin{acknowledgments}
    
We wish to acknowledge the helpful discussions with Mohammadhossein Shahsavari, William Walls, Sonja Steinbach, Ferdinand Flucht, and Thomas Hanemann. In addition, we thank Monika Raab for the characterization of the powders, Leonardo Facchini for polishing the samples and Karsten Tell for assistance with ultrasonic measurements. This work was supported by the DLR Space Administration with funds provided by the Federal Ministry for Economic Affairs and Climate Action (BMWK) based on a decision of the German Federal Parliament under Grant No. 50WM1945 (SoMaDy2). The APC was funded by Projekt DEAL. 
\end{acknowledgments}

\clearpage

\bibliography{References}

\end{document}